\documentclass[conference]{IEEEtran}
\IEEEoverridecommandlockouts

\usepackage[T1]{fontenc}
\usepackage{amsmath, amssymb}
\usepackage{cite}
\usepackage{graphicx}
\usepackage{booktabs}
\usepackage{siunitx}
\usepackage[hidelinks]{hyperref}
\usepackage{glossaries}
\usepackage{microtype}
\usepackage{tikz}
\usepackage{pgfplots}
\pgfplotsset{compat=1.18}
\usepgfplotslibrary{polar}
\usepackage{makecell}
\usetikzlibrary{arrows.meta,positioning,backgrounds, calc}

\graphicspath{{figures/}}
\newacronym{av}{AV}{Autonomous Vehicle}%
\newacronym{ad}{AD}{Autonomous Driving}%
\newacronym{ros2}{ROS~2}{Robot Operating System 2}%
\newacronym{ev}{EV}{Electric Vehicle}
\newacronym{avas}{AVAS}{Acoustic Vehicle Alerting System}
\newacronym{odd}{ODD}{operational design domain}

\newacronym{vrtf}{VRTF}{Vehicle-Related Transfer Function}
\newacronym{hrtf}{HRTF}{Head-Related Transfer Function}
\newacronym{tf}{TF}{Transfer Function}
\newacronym{ir}{IR}{Impulse Response}
\newacronym{fir}{FIR}{Finite Impulse Response}
\newacronym{ess}{ESS}{Exponential Sine Sweep}
\newacronym{doa}{DOA}{Direction of Arrival}
\newacronym{tdoa}{TDOA}{Time Difference of Arrival}
\newacronym{gcc}{GCC}{Generalized Cross-Correlation}
\newacronym{gccphat}{GCC-PHAT}{Generalized Cross-Correlation with Phase Transform}
\newacronym{srpphat}{SRP-PHAT}{Steered Response Power with Phase Transform}
\newacronym{cfd}{CFD}{Constant Fraction Discriminator}
\newacronym{snr}{SNR}{Signal-to-Noise Ratio}
\newacronym{bem}{BEM}{Boundary Element Method}
\newacronym{los}{LOS}{Line-of-Sight}
\newacronym{nlos}{NLOS}{Non-Line-of-Sight}

\newacronym{cad}{CAD}{Computer-Aided Design}
\newacronym{lidar}{LiDAR}{Light Detection and Ranging}
\newacronym{ptp}{PTP}{Precision Time Protocol}
\newacronym{rms}{RMS}{Root Mean Square}
\newacronym{cv}{CV}{Cross-Validation}
\newacronym{ci}{CI}{Confidence Interval}

\definecolor{TUMBlue1}{HTML}{003359}
\definecolor{TUMBlue2}{HTML}{005293}
\definecolor{TUMGreen}{HTML}{A2AD00}
\definecolor{TUMOrange}{HTML}{E37222}

\title{\LARGE \bf Hearing the Vehicle's Shadow: Vehicle-Related Transfer Functions for Acoustic Digital Twins}

\newif\ifanonymous
\newif\ifarxiv
\anonymousfalse
\arxivtrue

\newcommand{\testvehicle}{\ifanonymous a full-size research van\else EDGAR~\cite{Karle2023}, a full-size research van\fi}

\newcommand{\arxivnotice}{This work has been submitted to the IEEE for possible publication. Copyright may be transferred without notice, after which this version may no longer be accessible.}
\ifanonymous
    \author{Anonymous Author(s)}
\else
    \author{Marvin Seegert and Johannes Betz%
    \ifarxiv\thanks{\arxivnotice}\fi%
    \thanks{M. Seegert and J. Betz are with the Professorship of Autonomous Vehicle Systems, TUM School of Engineering and Design, Technical University of Munich, 85748 Garching, Germany; Munich Institute of Robotics and Machine Intelligence (MIRMI).}%
    }
\fi

\begin{document}
\bstctlcite{IEEEauthorlist:BSTcontrol}
\maketitle

\begin{abstract}
\sisetup{mode=text, detect-weight=true}
Microphones on autonomous vehicles can detect sirens and occluded road users, and road-acoustics simulators increasingly supply training and test data for these functions.
Yet these acoustic digital twins model microphones as points above ground, whereas sound from the far side reaches body-mounted microphones only around the vehicle, weaker and later.
We introduce the \acrfull{vrtf}, which describes this change in level and arrival time per microphone and direction, and estimate it between \SI{315}{\hertz} and \SI{8}{\kilo\hertz} from balloon bursts around the vehicle.
Referencing each burst to its line-of-sight microphones cancels its unknown level and spectrum, so no calibrated source or reference microphone is needed.
A compact model over source azimuth is integrated into a simulator as a receiver response.
Against independent loudspeaker measurements, the level error at shadowed microphones above \SI{1}{\kilo\hertz} is 20 to \SI{27}{\decibel} without the \acrshort{vrtf} and about \SI{5}{\decibel} with it, and the inter-microphone level-difference error drops to about a third.
A moving source confirms this within about \SI{5}{\meter}, while beyond \SI{8}{\meter} on a pass-by the measured shadow is shallower than predicted.
The vehicle body thus becomes part of the simulated receiver instead of an unmodeled sim-to-real gap.
\end{abstract}

\section{Introduction}
\label{sec:introduction}

\acrfullpl{av} are learning to listen.
Their microphones detect and localize emergency vehicles~\cite{Marchegiani2022, Sun2021}, reveal road users behind a corner before a camera sees them~\cite{Schulz2021}, and pick up the \acrfull{avas} of quiet electric vehicles.
Since recordings with the vehicle's own microphones are scarce, such functions are increasingly trained and tested in road-acoustics simulators~\cite{Damiano2022}. A siren classifier trained only on simulated data reportedly already performs well on real recordings~\cite{Damiano2024b}.
Used this way, a simulator becomes an acoustic digital twin of the vehicle~\cite{Hu2024}, provided its virtual microphones behave like the real ones.

\suppressfloats[t]
\begin{figure}[t]
    \centering
    \input{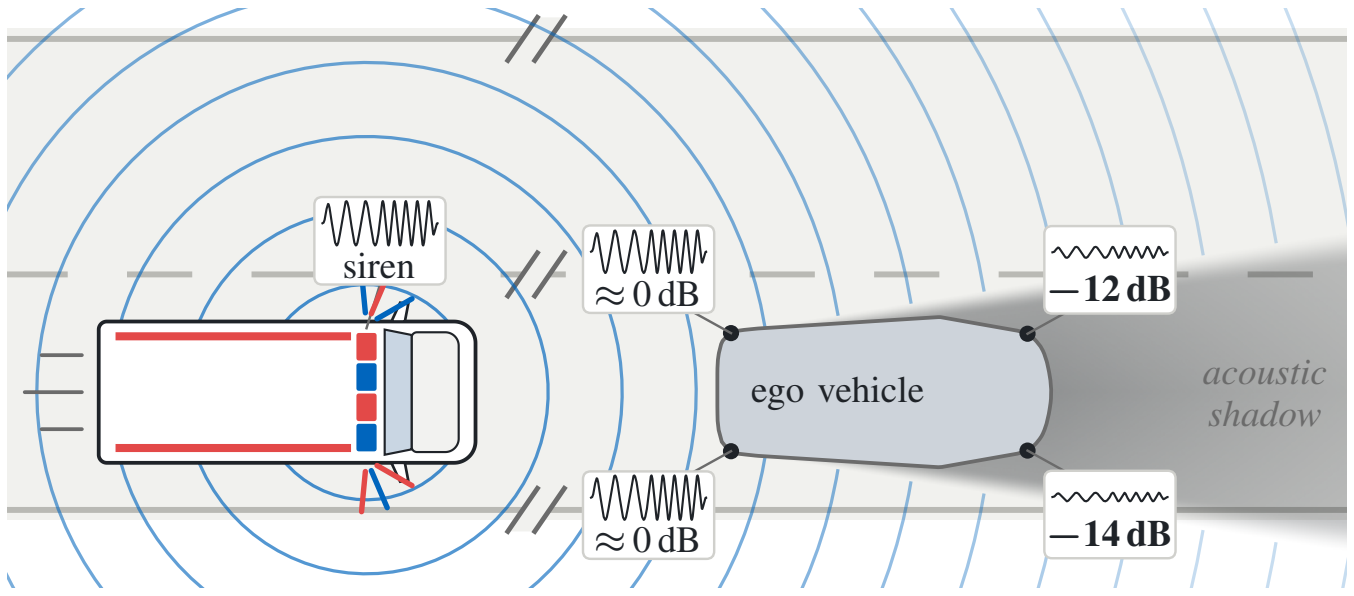}
    \caption{The vehicle body shadows its own microphones, yet simulators model them as points above the ground. Measurements at the parked test vehicle show that a siren from behind is \SIrange{12}{14}{\decibel} weaker at the front microphones than at such a point, in the band from \SIrange{1.3}{2.7}{\kilo\hertz}.}
    \label{fig:title_graphic}
\end{figure}

Yet the microphones of a car are not points in free field.
Mounted in the body, they hear a source on the far side only through sound that bends around the vehicle and therefore arrives weaker and later.
For a siren from behind, the front microphones in Fig.~\ref{fig:title_graphic} receive \SIrange{12}{14}{\decibel} less than without the body.
Simulators nevertheless model each microphone as a point receiver above the ground~\cite{Damiano2022, Priest2025}, and the error of localization networks trained on such data grows by a factor of two to four on real recordings~\cite{Banchero2025, He2021}.
Measuring the body response with a loudspeaker at hundreds of directions, as for heads and robots~\cite{Algazi2001, Li2016a}, is laborious, and simple diffraction formulas are unreliable for receivers on the diffracting surface~\cite{Papadakis2020}.

We estimate the response from balloon bursts, which are cheap, loud~\cite{GomezAgustina2025}, and a common impulse source in room acoustics~\cite{Paetynen2011, Abel2010}.
Each burst reaches some microphones directly and others only around the body.
Referencing it to the direct ones cancels its unknown level and spectrum, so the estimate needs the burst positions but neither a calibrated source nor a reference microphone.
The same kind of recording also serves the self-calibration of vehicle-mounted arrays~\cite{Seegert2026}.
New or existing calibration recordings thus provide both the array geometry and the response of the body, the two ingredients that tie the virtual microphones of such a twin to the real ones.

\begin{figure*}[t]
    \centering
    \input{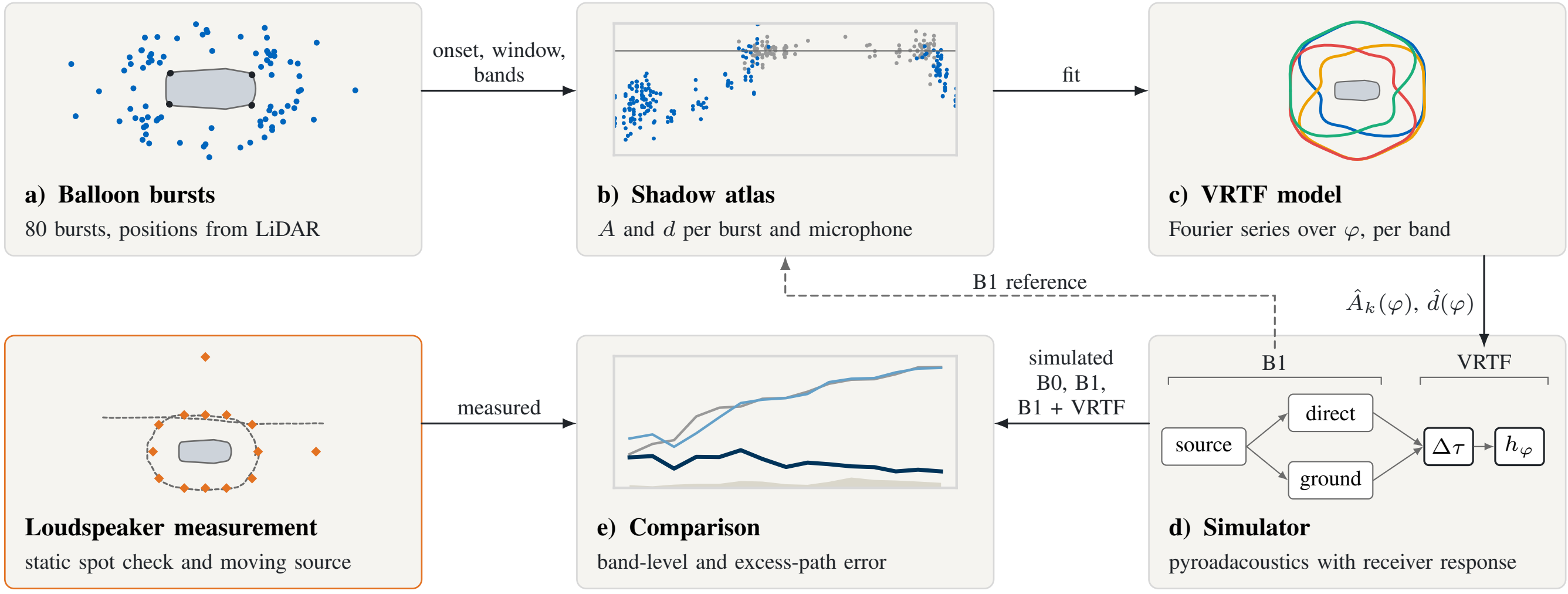}
    \caption{Estimation and validation of the \acrshort{vrtf}. Balloon bursts around the parked vehicle~a) give the excess level $A$ and the excess path $d$ of every burst and microphone relative to the baseline B1~b). Fourier series over the corner azimuth $\varphi$, one per band and fitted jointly~c), enter the simulator on top of B1 as a delay $\Delta\tau$ and a filter $h_\varphi$~d), whose output is compared with independent loudspeaker measurements~e).}
    \label{fig:vrtf_pipeline}
\end{figure*}

\begin{samepage}
We introduce the \acrfull{vrtf}, which describes how the body changes level and arrival time per microphone and direction, and use it to narrow the gap between simulated and recorded microphone signals.
Our contributions are:
\par
\end{samepage}
\begin{itemize}
    \item The \acrshort{vrtf} of body-mounted microphones and its estimation from balloon bursts.
    \item A compact representation and its integration into the open-source simulator pyroadacoustics as a receiver response.
    \item A validation against independent loudspeaker measurements, in which the \acrshort{vrtf} lowers the error at shadowed microphones above \SI{1}{\kilo\hertz} to about \SI{5}{\decibel}, versus \SIrange{20}{27}{\decibel} for free field plus ground, and a moving-source validation of how this accuracy fades with distance.
\end{itemize}

\section{Related Work}
\label{sec:related}

\emph{Acoustic perception and its simulation:}
Microphones extend the perception of \acrshortpl{av} to events outside the \acrlong{los}.
On research vehicles, arrays that detect and localize emergency vehicles~\cite{Marchegiani2022, Furletov2021, Sun2021} or reveal road users behind a corner~\cite{Schulz2021} mostly sit on the roof.
When microphones are integrated into the body instead, as at the corners of the car in~\cite{Banchero2025}, the vehicle itself shadows them for part of the directions.
Learning-based methods often rely on simulators such as pyroadacoustics~\cite{Damiano2022} and DynamicSound~\cite{Barbisan2026}, which render moving sources with Doppler, air absorption, and reflections.
An audio extension of the driving simulator CARLA relies on game-engine heuristics instead of a physical propagation model~\cite{Priest2025}.
These simulators model each microphone as a point receiver above the ground, which does not hold for microphones integrated into a vehicle~\cite{Banchero2025, Ahrens2023}.
In~\cite{Banchero2025}, absorbers emulate the occlusion by the body in the laboratory, and the localization error doubles from simulated to real recordings.
The simulation in~\cite{Ahrens2023} includes a car-related transfer function measured at selected microphone positions, but the measurement is not described and its accuracy is not quantified.
Numerical studies of the car body have mainly addressed sources on the vehicle, showing for an \acrshort{avas} loudspeaker that ray tracing without diffraction predicts no sound in the shadow of the body~\cite{Caillet2019}.

\emph{Platform transfer functions:}
For other microphone carriers, the acoustic effect of the platform is part of the signal model, from \acrfullpl{hrtf} on dense grids of directions~\cite{Algazi2001} and robot heads~\cite{Li2016a} to wearable devices and drones, whose responses are termed device- and drone-related transfer functions~\cite{Corey2019, Manamperi2024, Manamperi2022}.
Even a human torso attenuates sound from behind at a chest-worn microphone by about \SI{8}{\decibel}~\cite{Corey2019}.
How faithfully the acoustics are modeled matters for sound localization.
A robot direction-of-arrival network trained on simulated data has about four times the error of one trained on real recordings~\cite{He2021}. Steered response power with a generic acoustic model of the array instead of a free-field model reduces the localization error in noise by more than \SI{60}{\percent}~\cite{Mueller2025}.
Nevertheless, simulated training data rarely include receiver directivity~\cite{Srivastava2023}.
Truncated basis expansions describe a measured array response with few coefficients and filter calibration noise~\cite{Belloni2007}, which allows fewer directions to be sampled~\cite{Manamperi2024}. \acrshortpl{hrtf} have been estimated from unknown sources using a recorded reference signal~\cite{Durkovic2010} or a learned source prior~\cite{Jayaram2023}.
Predictions with barrier formulas deviate by about \SI{10}{\decibel} from finite-element results when the source or receiver is close to the diffracting surface~\cite{Papadakis2020}, as a body-mounted microphone is.

\emph{Impulsive sources and self-calibration:}
Balloon bursts are cheap and loud, but they are not ideal sources, as their directivity deviates by \SIrange{6}{9}{\decibel} below \SI{500}{\hertz}~\cite{Paetynen2011}, their level varies by about \SI{2}{\decibel} from burst to burst~\cite{GomezAgustina2025}, and the nulls of their spectrum make band energies more robust than deconvolution~\cite{Abel2010}.
Array self-calibration exploits such events, for example hand claps~\cite{Gaubitch2013} or balloon bursts around a vehicle~\cite{Seegert2026}, to estimate microphone positions, emission times, and channel delays.
Some methods additionally estimate per-channel gains~\cite{Sachar2005} or relative sensitivities~\cite{Ivanov2024}, but none estimates a response that depends on the source direction.

To the best of our knowledge, no work defines the transfer function of a vehicle body for microphones mounted on it, estimates it per microphone and direction without a calibrated source, or validates it quantitatively against independent measurements.

\section{Vehicle-Related Transfer Function}
\label{sec:vrtf}
Fig.~\ref{fig:vrtf_pipeline} outlines the estimation and validation.

All positions are given in the vehicle frame ($x$ forward, $y$ left, $z$ up, heights above the road).
Microphone $m \in \{0, \dots, 7\}$ is located at $\mathbf{p}_m$, a source at $\mathbf{x}_\mathrm{s}$, and $\mathbf{x}_\mathrm{c}$ is the array center.
Source events (balloon bursts or loudspeaker positions) are indexed by $i$, with positions $\mathbf{x}_i$, and the 15 third-octave bands by $k$ (center frequencies $f_k$ from \SIrange{315}{8000}{\hertz}).

\subsection{Definition}
\label{sec:vrtf_def}
For microphone $m$ and a source at $\mathbf{x}_\mathrm{s}$, the \acrshort{vrtf} relates the received pressure to that of the same source at $\mathbf{p}_m$ without the vehicle but above the same ground,
\begin{equation}
H_m(f, \mathbf{x}_\mathrm{s}) = \frac{P_m(f, \mathbf{x}_\mathrm{s})}{P_m^{\mathrm{B1}}(f, \mathbf{x}_\mathrm{s})},
\label{eq:vrtf_def}
\end{equation}
\begin{equation}
P_m^{\mathrm{B1}}(f, \mathbf{x}_\mathrm{s}) = S(f) \left( \frac{e^{-j\kappa r_m}}{r_m} + \Gamma(f, \vartheta_m)\, \frac{e^{-j\kappa r'_m}}{r'_m} \right),
\label{eq:b1}
\end{equation}
where $S$ is the source spectrum, $\kappa = 2\pi f / c$, $r_m = \lVert \mathbf{p}_m - \mathbf{x}_\mathrm{s} \rVert$ and $r'_m$ are the distances from the source and from its image below the road. $\Gamma$ is the reflection factor of the asphalt at the angle of incidence $\vartheta_m$ (air absorption omitted).
The denominator is the free-field-plus-ground model of road-acoustics simulators.
Referencing $H_m$ to B1 instead of the free field confines it to the vehicle body, since the ground reflection arrives within the analysis window of Sec.~\ref{sec:vrtf_est} and its height-dependent interference would otherwise enter $H_m$.
We assume that the body acts on the direct and the ground-reflected path alike, i.e., $H_m$ multiplies the sum in~\eqref{eq:b1}.
Both paths arrive from the same azimuth and differ only in elevation.
In~\cite{Ahrens2023} the term car-related transfer function has been used without a formal definition, which~\eqref{eq:vrtf_def} provides for any vehicle body.

Without a calibrated source, $|S|$ is unknown and $H_m$ is identifiable only relative to unobstructed microphones.
We fix the scale by setting $|H_a| = 1$ on average, in decibels, over the \acrfull{los} microphones~$a$ of each source position.
A response common to all microphones, such as the direction-independent part of the pressure increase at the flush mounting, therefore cancels and is not part of $H_m$.
We describe $H_m$ by two quantities, the excess level $A_{m,k}$ in band $k$ and the excess path $d_m \geq 0$ of the main arrival, and complete the phase as minimum phase (Sec.~\ref{sec:vrtf_sim}).
For simplicity, we assume that both depend on $\mathbf{x}_\mathrm{s}$ only through the corner azimuth $\varphi_m$ of~\eqref{eq:corner} and neglect distance and elevation (distance tested in Sec.~\ref{sec:res_moving}).

\subsection{Estimation from Balloon Bursts}
\label{sec:vrtf_est}
We use 80 balloon bursts recorded around the parked vehicle in two sessions on the same asphalt.
The balloons were hand-held at a median distance of \SI{2.0}{\meter} from the hull, at elevations of \SIrange{-6}{30}{\degree} (median \SI{10}{\degree}) seen from the array, with random puncture direction.
The balloon centers are localized in the \acrshort{lidar} point cloud, and a ray test of each balloon-microphone segment against the \acrshort{cad} hull labels the path \acrshort{los} or \acrfull{nlos}.
Half of the 640 paths are blocked.
The estimator below also processes the loudspeaker \acrfullpl{ir} of Sec.~\ref{sec:spotcheck}.

\emph{Anchors:}
All quantities are taken relative to the set $\mathcal{L}_i$ of valid \acrshort{los} microphones of event~$i$.
For a per-microphone quantity $Q_{i,m}$ (per band, if applicable), the anchored value is
\begin{equation}
\mathcal{R}\{Q\}_{i,m} = Q_{i,m} - \frac{1}{|\mathcal{L}_i^{\setminus m}|} \sum_{a \in \mathcal{L}_i^{\setminus m}} Q_{i,a},
\label{eq:anchor}
\end{equation}
with $\mathcal{L}_i^{\setminus m} = \mathcal{L}_i \setminus \{m\}$.
Excluding $m$ from its own reference makes the anchored values of the \acrshort{los} microphones, whose true excess is nominally zero, a conservative measure of the estimator's noise floor.

\emph{Excess path:}
The onset $t_{i,m}$ is the first instant at which the signal envelope, smoothed with a \SI{3}{\kilo\hertz} low-pass, reaches half its maximum (\SI{-6}{\decibel}) within a few milliseconds of the straight-line arrival predicted from the \acrshort{los} microphones.
Unlike a trigger at a small fraction of the maximum, this picks the main rise rather than the leading foot of weak, low-pass-filtered arrivals in the shadow.
With $r_{i,m} = \lVert \mathbf{p}_m - \mathbf{x}_i \rVert$, the excess path is
\begin{equation}
d_{i,m} = \mathcal{R}\{c\, t - r\}_{i,m},
\label{eq:excess_path}
\end{equation}
in which the unknown emission time cancels.
The speed of sound $c$ of each balloon session is estimated jointly with the microphone positions from the \acrshort{los} arrivals.
The arrivals alone barely separate the two, so tape-measured distances between the corner microphones fix the array scale.

\emph{Excess level:}
A \SI{10}{\milli\second} Tukey window $w$ starting shortly before the onset selects the direct sound, the ground reflection and the diffraction and reflections at the body, which should exclude reflections from the surroundings.
The band level of the recorded signal $y_{i,m}$ is
\begin{equation}
L_{i,m,k} = 10 \log_{10} \int_{\mathcal{B}_k} \bigl| \mathcal{F}\{ w(t - t_{i,m})\, y_{i,m}(t) \}(f) \bigr|^2 \,\mathrm{d}f,
\label{eq:band_level}
\end{equation}
with $\mathcal{B}_k = [2^{-1/6} f_k,\, 2^{1/6} f_k]$.
The reference level $L^{\mathrm{B1}}_{i,m,k}$ follows from~\eqref{eq:band_level} for the B1 \acrshort{ir} of the same geometry (unit source, pyroadacoustics~\cite{Damiano2022}, same asphalt and air), with the window aligned to its direct arrival.
The excess level is
\begin{equation}
A_{i,m,k} = \mathcal{R}\bigl\{L - L^{\mathrm{B1}}\bigr\}_{i,m,k}.
\label{eq:excess_level}
\end{equation}
The anchor mean removes the unknown level and spectrum of the source per event and band, and the B1 reference removes the height-dependent ground interference as far as the heights are known.
The directivity of the source differs between the directions of the microphones and, with random puncture directions, remains as scatter between bursts.
A level is declared as valid if the channel stays below $0.7$ of full scale, the band signal-to-noise ratio exceeds \SI{10}{\decibel}, and at least one valid anchor exists.
Bursts whose \acrshort{los} anchors deviate from the straight-line prediction by a \acrfull{rms} excess path of more than \SI{25}{\centi\meter} (about three times the \acrshort{los} scatter) are excluded, since this indicates a wrong source position or burst association.
The resulting shadow atlas consists of the triples $(\varphi_{i,m}, A_{i,m,k}, d_{i,m})$, with $\varphi_{i,m}=\varphi_m(\mathbf{x}_i)$.

\subsection{Representation}
\label{sec:vrtf_rep}
\begin{figure*}[t]
    \centering
    \input{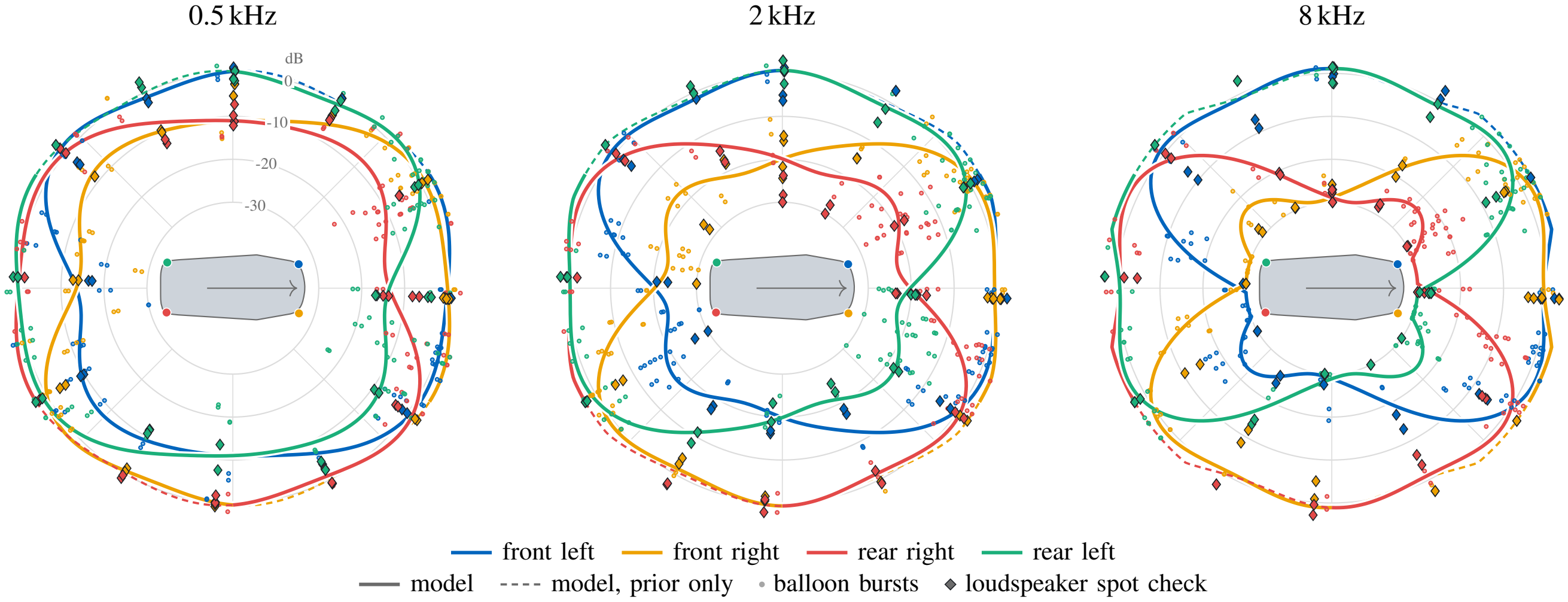}
    \caption{\acrshort{vrtf} of the four corner microphones at 0.5, 2, and \SI{8}{\kilo\hertz}, shown as excess level~\eqref{eq:excess_level} over the source direction and clipped to the plotted range. One model (Sec.~\ref{sec:vrtf_rep}) serves all corners through the mirror-symmetric corner frame~\eqref{eq:corner}. Where no valid balloon levels exist, it rests on the prior alone (dashed). The loudspeaker spot check is independent of the fit.}
    \label{fig:vrtf_lobes}
\end{figure*}

The measured responses of the four corners are nearly mirror-symmetric (balloon points in Fig.~\ref{fig:vrtf_lobes}, residuals in Sec.~\ref{sec:res_atlas}).
We therefore express the source direction for microphone $m$ in a corner frame,
\begin{equation}
\varphi_m(\mathbf{x}_\mathrm{s}) = \operatorname{atan2}\bigl(\xi^y_m u_y,\, \xi^x_m u_x\bigr), \quad \mathbf{u} = \mathbf{x}_\mathrm{s} - \mathbf{x}_\mathrm{c},
\label{eq:corner}
\end{equation}
with $\xi^x_m = -1$ for the rear and $\xi^y_m = -1$ for the right microphones and $+1$ otherwise.
In this frame, every microphone sits near $+20^\circ$, $0^\circ$ points ahead of its own end of the vehicle, $+90^\circ$ along its own flank, $-90^\circ$ to the opposite flank, and $\pm 180^\circ$ to the other end.
One model then serves all microphones, $\hat{A}_{m,k}(\mathbf{x}_\mathrm{s}) = \hat{A}_k(\varphi_m)$ and $\hat{d}_m(\mathbf{x}_\mathrm{s}) = \hat{d}(\varphi_m)$.
Both build on truncated Fourier series in azimuth, a common representation of direction-dependent array responses~\cite{Belloni2007}:
\begin{align}
\hat{A}_k(\varphi) &= a_{k,0} + \sum_{n=1}^{N} \bigl(a_{k,n}\cos n\varphi + b_{k,n}\sin n\varphi\bigr), \label{eq:vrtf_fourier}\\
\hat{d}(\varphi) &= s \ln\bigl(1 + e^{\tilde{d}(\varphi)/s}\bigr), \label{eq:vrtf_delay}
\end{align}
where $\tilde{d}$ is a Fourier series like~\eqref{eq:vrtf_fourier} of order $N_d$.
The softplus link with scale $s = \SI{2}{\centi\meter}$ enforces $\hat{d} \geq 0$ and bends smoothly to zero in the \acrshort{los} sector.
The magnitude coefficients of all 15 bands are fitted jointly to the valid atlas points with a Huber loss, a curvature penalty $\lambda_\varphi \sum_n n^4 (a_{k,n}^2 + b_{k,n}^2)$, proportional to the integrated squared second derivative of~\eqref{eq:vrtf_fourier}, and a second-difference penalty $\lambda_f$ that couples the coefficients of adjacent bands ($\lambda_\varphi = 0.01$, $\lambda_f = 1000$).
In the balloon data, the microphones closest to an own-side burst clip, so valid levels are nearly absent at $+30^\circ$ to $+90^\circ$.
There, pseudo-observations at \SI{0}{\decibel} with $\sigma = \SI{6}{\decibel}$ act as a prior.
This is the nominal excess of an unobstructed microphone and was fixed before the spot check.
The sector is flagged as not validated by balloons.
The excess path~\eqref{eq:vrtf_delay} is fitted to $d_{i,m}$ of all non-outlier bursts.
The orders $N = 6$ and $N_d = 4$ lie within \SI{1}{\percent} of the minimum error of a 10-fold \acrfull{cv} grouped by balloon, and the model is compared with a nearest-neighbor interpolation of the atlas.

\subsection{Simulator Integration}
\label{sec:vrtf_sim}
The simulator pyroadacoustics~\cite{Damiano2022} renders each source-microphone pair as a direct and a ground-reflected path with variable-length delay lines (Doppler), spherical spreading, air absorption, and an angle-dependent reflection filter of the asphalt.
We add a receiver response per microphone that delays both paths by $\Delta\tau_m = \hat{d}(\varphi_m)/c$ and filters their sum,
\begin{equation}
y_m(t) = h_{\varphi_m(t)} * \bigl[ y^{\mathrm{dir}}_m(t - \Delta\tau_m) + y^{\mathrm{gnd}}_m(t - \Delta\tau_m) \bigr],
\label{eq:hook}
\end{equation}
which realizes $P_m = H_m P_m^{\mathrm{B1}}$ of~\eqref{eq:vrtf_def}.
Since $\varphi_m(t)$ is the instantaneous azimuth, moving sources need no extra treatment, and other path-based simulators such as DynamicSound~\cite{Barbisan2026} could apply the response in the same way.
The minimum-phase \acrfull{fir} filter $h_\varphi$ with 128 taps (\SI{2.7}{\milli\second}) reproduces the modeled band levels $\hat{A}_k(\varphi)$ on a \SI{1}{\degree} azimuth grid.
To avoid overstating an uncertain shadow, it applies only part of the modeled attenuation below \SI{1}{\kilo\hertz} (Sec.~\ref{sec:res_atlas}), rising from one half at \SI{315}{\hertz} to all of it at \SI{1}{\kilo\hertz}.
Its third-octave levels match this target within \SI{0.4}{\decibel} \acrshort{rms}.
Delay and taps are interpolated linearly between grid azimuths.
A minimum-phase filter concentrates the main arrival at its first tap, so the excess path enters through $\Delta\tau_m$ only, while the frequency-dependent group delay of $h_\varphi$ is not compensated.

\section{Experimental Design}
\label{sec:setup}
\subsection{Vehicle and Microphone Array}
The test vehicle is \testvehicle{} with eight microphones in four closely spaced pairs (about \SI{4}{\centi\meter}) near the body corners.
They are flush-mounted in the body panels, \SI{0.53}{\meter} (front) and \SI{0.71}{\meter} (rear) above the road, with a diagonal aperture of \SI{4.9}{\meter}, and sampled synchronously at \SI{48}{\kilo\hertz}.
Their positions in the vehicle frame were estimated jointly with~$c$ from the \acrshort{los} arrivals of the balloon bursts.
The microphone gains are fixed and no calibrated reference exists, so all quantities in this paper are relative.

\subsection{Loudspeaker Spot Check}
\label{sec:spotcheck}
\emph{Measurement:}
The spot check uses an independent source on a different day, on the same asphalt as the balloon bursts.
A hand-held loudspeaker, about \SI{1.3}{\meter} above the road and pointed at the array center, was placed by tape measure at 14 positions: 12 on a ring \SI{2.5}{\meter} from the hull every \SI{30}{\degree} and two far points at \SI{8}{\meter}.
At each position it played five exponential sine sweeps (\SI{3}{\second}, \SI{80}{\hertz} to \SI{16}{\kilo\hertz}).
Three positions were measured twice and serve as test-retest pairs.
Over all measurements, no channel clipped.
The loudspeaker directivity $D_k(\theta)$ was measured separately at \SI{1}{\meter} and \SIlist{0;30;60;90}{\degree} off axis.

\emph{Processing:}
Since playback and recording are not synchronized, the sweeps are located by cross-correlation, corrected for the clock drift, and deconvolved with the inverse sweep~\cite{Farina2000}.
All eight channels share one clock, so inter-channel delays are exact.
The band energies are averaged over the five sweeps, and the excess path is their median.
The source position is estimated from the time differences of arrival at the \acrshort{los} microphones, with the height fixed at \SI{1.3}{\meter} and a Gaussian prior ($\sigma = \SI{10}{\centi\meter}$) around the nominal position, which also serves as a sensitivity check.
As this already uses the \acrshort{los} arrivals, $c$ is taken from a nearby weather station (\SI{7.3}{\celsius}, \SI{76}{\percent}, $c = \SI{336.3}{\meter\per\second}$).
Before~\eqref{eq:excess_level}, the levels are corrected for the loudspeaker directivity $D_k(\theta_{i,m})$, with $\theta_{i,m}$ the horizontal angle between the loudspeaker axis and microphone~$m$.
The measured excess path $d^{\mathrm{meas}}_{i,m}$ and excess level $A^{\mathrm{meas}}_{i,m,k}$ then follow from \eqref{eq:excess_path} and~\eqref{eq:excess_level} with the B1 reference of the measured geometry.

\subsection{Baselines}
\label{sec:baselines}
We compare B1 + \acrshort{vrtf}, the simulator with the receiver response~\eqref{eq:hook}, with two baselines in pyroadacoustics~\cite{Damiano2022}: free field (B0) and free field plus ground (B1,~\eqref{eq:b1}).
For each spot-check position, an impulse from an omnidirectional source is passed through the static simulator, and the simulated \acrshortpl{ir} are processed with the same onset detector, window, and bands as the measurement.
This gives $L^{X}_{i,m,k}$ and $d^{X}_{i,m}$ for $X \in \{\mathrm{B0}, \mathrm{B1}, \text{B1 + \acrshort{vrtf}}\}$.
Applying one estimator to measured and simulated responses makes the comparison independent of its conventions, such as the window and the onset definition.

\subsection{Evaluation Measures}
\label{sec:metrics}
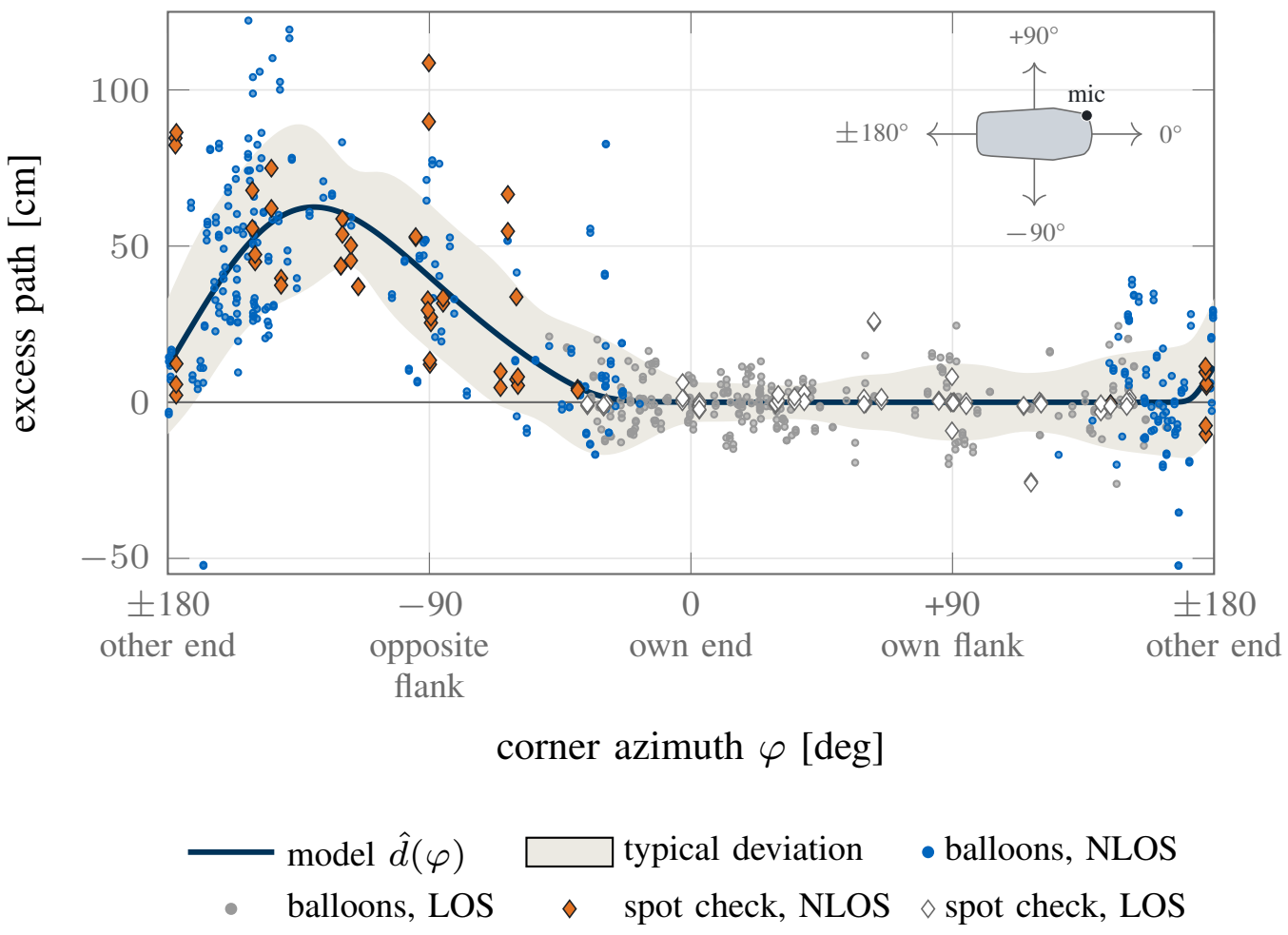
\begin{figure}[t]
    \centering
    \providecommand{\excesspathdir}{figures/excess_path}
\definecolor{cink}{HTML}{1F2328}\definecolor{cmuted}{HTML}{6B6B6B}\definecolor{cgrid}{HTML}{E4E4E4}%
\definecolor{cband}{HTML}{ECEAE3}\definecolor{cbal}{HTML}{0065BD}\definecolor{cspot}{HTML}{E37222}%
\definecolor{clos}{HTML}{999999}\definecolor{ccar}{HTML}{CDD3DA}\definecolor{cmodel}{HTML}{003359}%
\begin{tikzpicture}
\begin{axis}[name=ax, width=\columnwidth, height=0.62\columnwidth, xmin=-180, xmax=180, ymin=-55, ymax=125,
  xtick={-180,-90,0,90,180},
  xticklabels={{$\pm$180\\other end},{$-$90\\opposite\\flank},{0\\own end},{+90\\own flank},{$\pm$180\\other end}},
  xticklabel style={align=center, font=\scriptsize, text=cmuted}, yticklabel style={font=\scriptsize, text=cmuted},
  xlabel={corner azimuth $\varphi$ [deg]}, ylabel={excess path [cm]}, label style={font=\footnotesize},
  grid=major, grid style={cgrid, line width=0.3pt}, axis line style={cmuted}, tick style={cmuted},
  legend style={at={(0.5,-0.42)}, anchor=north, legend columns=3, draw=none, font=\scriptsize,
    /tikz/every even column/.append style={column sep=4pt}}, legend cell align=left]
  \addplot[fill=cband, draw=none, forget plot] table[col sep=comma, x=phi, y=d]{\excesspathdir/band.csv} -- cycle;
  \addplot[cmuted, line width=0.4pt, forget plot] coordinates {(-180,0) (180,0)};
  \addplot[only marks, mark=*, mark size=0.6pt, color=clos, mark options={draw=none, fill=clos, fill opacity=0.6}, forget plot]
    table[col sep=comma, x=phi, y=d]{\excesspathdir/balloon_los.csv};
  \addplot[only marks, mark=*, mark size=0.6pt, color=cbal, mark options={draw=none, fill=cbal, fill opacity=0.6}, forget plot]
    table[col sep=comma, x=phi, y=d]{\excesspathdir/balloon_nlos.csv};
  \addplot[cmodel, line width=1.1pt, no markers] table[col sep=comma, x=phi, y=d]{\excesspathdir/model.csv};
  \addlegendentry{model $\hat d(\varphi)$}
  \addlegendimage{area legend, fill=cband, draw=none}\addlegendentry{typical deviation}
  \addlegendimage{only marks, mark=*, mark size=1pt, color=cbal, mark options={draw=none, fill=cbal}}\addlegendentry{balloons, NLOS}
  \addlegendimage{only marks, mark=*, mark size=1pt, color=clos, mark options={draw=none, fill=clos}}\addlegendentry{balloons, LOS}
  \addplot[only marks, mark=diamond*, mark size=1.7pt, color=cink, mark options={draw=cink, line width=0.3pt, fill=cspot}]
    table[col sep=comma, x=phi, y=d]{\excesspathdir/spot_nlos.csv};
  \addlegendentry{spot check, NLOS}
  \addplot[only marks, mark=diamond*, mark size=1.7pt, color=cmuted, mark options={draw=cmuted, line width=0.3pt, fill=white}]
    table[col sep=comma, x=phi, y=d]{\excesspathdir/spot_los.csv};
  \addlegendentry{spot check, LOS}
\end{axis}
\begin{scope}[shift={(ax.north east)}, xshift=-1.25cm, yshift=-0.85cm, font=\tiny, text=cink]
  \draw[->, cmuted, line width=0.3pt] (0,0) -- (0.75,0) node[right] {0\textdegree};
  \draw[->, cmuted, line width=0.3pt] (0,0) -- (0,0.5) node[above] {+90\textdegree};
  \draw[->, cmuted, line width=0.3pt] (0,0) -- (0,-0.5) node[below] {$-$90\textdegree};
  \draw[->, cmuted, line width=0.3pt] (0,0) -- (-0.75,0) node[left] {$\pm$180\textdegree};
  \draw[fill=ccar, draw=cmuted, line width=0.3pt, line join=round] (-0.302,-0.153) -- (0.129,-0.180) -- (0.138,-0.179) -- (0.319,-0.147) -- (0.326,-0.145) -- (0.344,-0.140) -- (0.348,-0.137) -- (0.352,-0.135) -- (0.362,-0.124) -- (0.364,-0.122) -- (0.372,-0.113) -- (0.377,-0.106) -- (0.380,-0.099) -- (0.384,-0.091) -- (0.388,-0.077) -- (0.389,-0.075) -- (0.393,-0.059) -- (0.394,-0.052) -- (0.395,-0.048) -- (0.397,-0.037) -- (0.398,-0.027) -- (0.399,-0.022) -- (0.400,-0.016) -- (0.400,0.005) -- (0.400,0.005) -- (0.400,0.007) -- (0.398,0.028) -- (0.395,0.048) -- (0.393,0.058) -- (0.390,0.070) -- (0.389,0.074) -- (0.383,0.092) -- (0.380,0.099) -- (0.375,0.109) -- (0.374,0.110) -- (0.365,0.121) -- (0.361,0.126) -- (0.349,0.136) -- (0.343,0.140) -- (0.323,0.146) -- (0.319,0.147) -- (0.135,0.180) -- (0.129,0.180) -- (-0.291,0.153) -- (-0.303,0.153) -- (-0.325,0.150) -- (-0.336,0.149) -- (-0.353,0.147) -- (-0.367,0.142) -- (-0.371,0.140) -- (-0.383,0.128) -- (-0.388,0.123) -- (-0.391,0.115) -- (-0.396,0.095) -- (-0.397,0.090) -- (-0.399,0.077) -- (-0.400,0.058) -- (-0.400,0.045) -- (-0.400,0.032) -- (-0.400,-0.034) -- (-0.400,-0.051) -- (-0.399,-0.069) -- (-0.397,-0.091) -- (-0.389,-0.119) -- (-0.377,-0.134) -- (-0.371,-0.140) -- (-0.356,-0.146) -- (-0.350,-0.147) -- (-0.327,-0.150) -- (-0.309,-0.152) -- cycle;
  \fill[cink, draw=white, line width=0.2pt] (0.365,0.129) circle (1.1pt);
  \node[anchor=south, inner sep=1pt] at (0.365,0.179) {mic};
\end{scope}
\end{tikzpicture}
    \caption{Excess path over the corner azimuth~\eqref{eq:corner}, which the inset illustrates for the front-left microphone. The band around the model~\eqref{eq:vrtf_delay} marks the typical deviation of a single event. The loudspeaker spot check is independent of the fit.}
    \label{fig:excess_path}
\end{figure}

\emph{Band-level error:}
Per position and band, a gain fitted to the \acrshort{los} microphones absorbs the unknown loudspeaker level and spectrum,
\begin{equation}
e^{X}_{i,m,k} = \mathcal{R}\bigl\{L^{\mathrm{meas}} - L^{X}\bigr\}_{i,m,k}.
\label{eq:band_error}
\end{equation}
For B1, this error equals the measured excess level $A^{\mathrm{meas}}_{i,m,k}$, and for B1 + \acrshort{vrtf} it is $A^{\mathrm{meas}}_{i,m,k} - \mathcal{R}\{\hat{A}\}_{i,m,k}$ up to the \acrshort{fir} design error and the low-frequency weighting.
We report the \acrshort{rms} of $e^X$ per band over the \acrshort{nlos} microphones.
Two references put this error in context: the balloon \acrshort{cv} error of the model and the test-retest error of a single take, $\bigl(\overline{(A^{(1)} - A^{(2)})^2}/2\bigr)^{1/2}$.

\emph{Inter-microphone level difference and excess path:}
The level-difference error $\Delta L_{i,m,k} - \Delta L_{i,m',k}$ of two microphones, with $\Delta L = L^{\mathrm{meas}} - L^{X}$, needs no gain, and we evaluate it for the left-right and front-rear pairs of corners.
The excess-path error is $d^{\mathrm{meas}}_{i,m} - d^{X}_{i,m}$ for the \acrshort{nlos} microphones, where B0 and B1 predict $d^X \approx 0$.

\subsection{Moving Source}
\label{sec:passby_method}
On the same asphalt, a person carried the loudspeaker once around the vehicle at about \SI{2.5}{\meter} from the body and once along its left flank at about \SI{2}{\meter}, from \SI{11}{\meter} behind to \SI{11}{\meter} ahead of it.
The loudspeaker was held about \SI{1.3}{\meter} above the road, pointed at the array center, and played a synthesized two-tone siren following DIN~14610.
B0, B1, and B1 + \acrshort{vrtf} are simulated with the same siren along the \acrshort{lidar} track of the person.
We compare levels in the siren band from \SIrange{1.3}{2.7}{\kilo\hertz}, which holds harmonics of both tones, in frames of \SI{0.25}{\second}, corrected for the loudspeaker directivity as in Sec.~\ref{sec:spotcheck}.
A ray test against the \acrshort{cad} hull labels each frame and microphone \acrshort{los} or \acrshort{nlos}, and one gain per take and model, the median level difference over its \acrshort{los} observations, aligns simulation and measurement.

\section{Results and Discussion}
\label{sec:results}

\subsection{Shadow Atlas and VRTF Model}
\label{sec:res_atlas}
\begin{figure}[t]
    \centering
    \providecommand{\spoterrordir}{figures/spot_error}
\definecolor{cink}{HTML}{1F2328}\definecolor{cmuted}{HTML}{6B6B6B}\definecolor{cgrid}{HTML}{E4E4E4}%
\definecolor{cfloor}{HTML}{DAD7CB}\definecolor{cbzero}{HTML}{999999}\definecolor{cbone}{HTML}{64A0C8}%
\definecolor{cbtwo}{HTML}{003359}%
\begin{tikzpicture}
\begin{axis}[width=\columnwidth, height=0.6\columnwidth, xmode=log, xmin=0.29, xmax=8.7, ymin=0, ymax=30,
  xtick={0.5,1,2,4,8}, xticklabels={0.5,1,2,4,8}, ytick={0,10,20,30}, log basis x=10,
  xlabel={third-octave band [kHz]}, ylabel={RMS error, NLOS [dB]}, label style={font=\footnotesize},
  ticklabel style={font=\scriptsize, text=cmuted}, grid=major, grid style={cgrid, line width=0.3pt},
  axis line style={cmuted}, tick style={cmuted}, minor tick num=0,
  legend style={at={(0.5,-0.3)}, anchor=north, legend columns=2, draw=none, font=\scriptsize,
    /tikz/every even column/.append style={column sep=6pt}}, legend cell align=left]
  \addplot[fill=cfloor, draw=none, forget plot] table[col sep=comma, x=f, y=retest]{\spoterrordir/spot_error.csv} \closedcycle;
  \addplot[cbzero, line width=0.8pt, mark=*, mark size=1.1pt, mark options={fill=cbzero, draw=white, line width=0.2pt}]
    table[col sep=comma, x=f, y=B0]{\spoterrordir/spot_error.csv};
  \addlegendentry{B0: free field}
  \addplot[cbone, line width=0.8pt, mark=*, mark size=1.1pt, mark options={fill=cbone, draw=white, line width=0.2pt}]
    table[col sep=comma, x=f, y=B1]{\spoterrordir/spot_error.csv};
  \addlegendentry{B1: free field + ground}
  \addplot[cbtwo, line width=1.3pt, mark=*, mark size=1.3pt, mark options={fill=cbtwo, draw=white, line width=0.2pt}]
    table[col sep=comma, x=f, y=B2]{\spoterrordir/spot_error.csv};
  \addlegendentry{B1 + VRTF}
  \addplot[cbtwo, line width=0.6pt, dash pattern=on 3pt off 2pt, no markers]
    table[col sep=comma, x=f, y=cv]{\spoterrordir/spot_error.csv};
  \addlegendentry{balloon cross-validation}
  \addlegendimage{area legend, fill=cfloor, draw=none}\addlegendentry{test--retest (single take)}
\end{axis}
\end{tikzpicture}
    \caption{\acrshort{rms} band-level error~\eqref{eq:band_error} of the loudspeaker spot check at the \acrshort{nlos} microphones, after fitting one gain per position and band to the \acrshort{los} microphones. The cross-validation on the balloons and the test-retest scatter of a single take serve as references.}
    \label{fig:spot_error}
\end{figure}
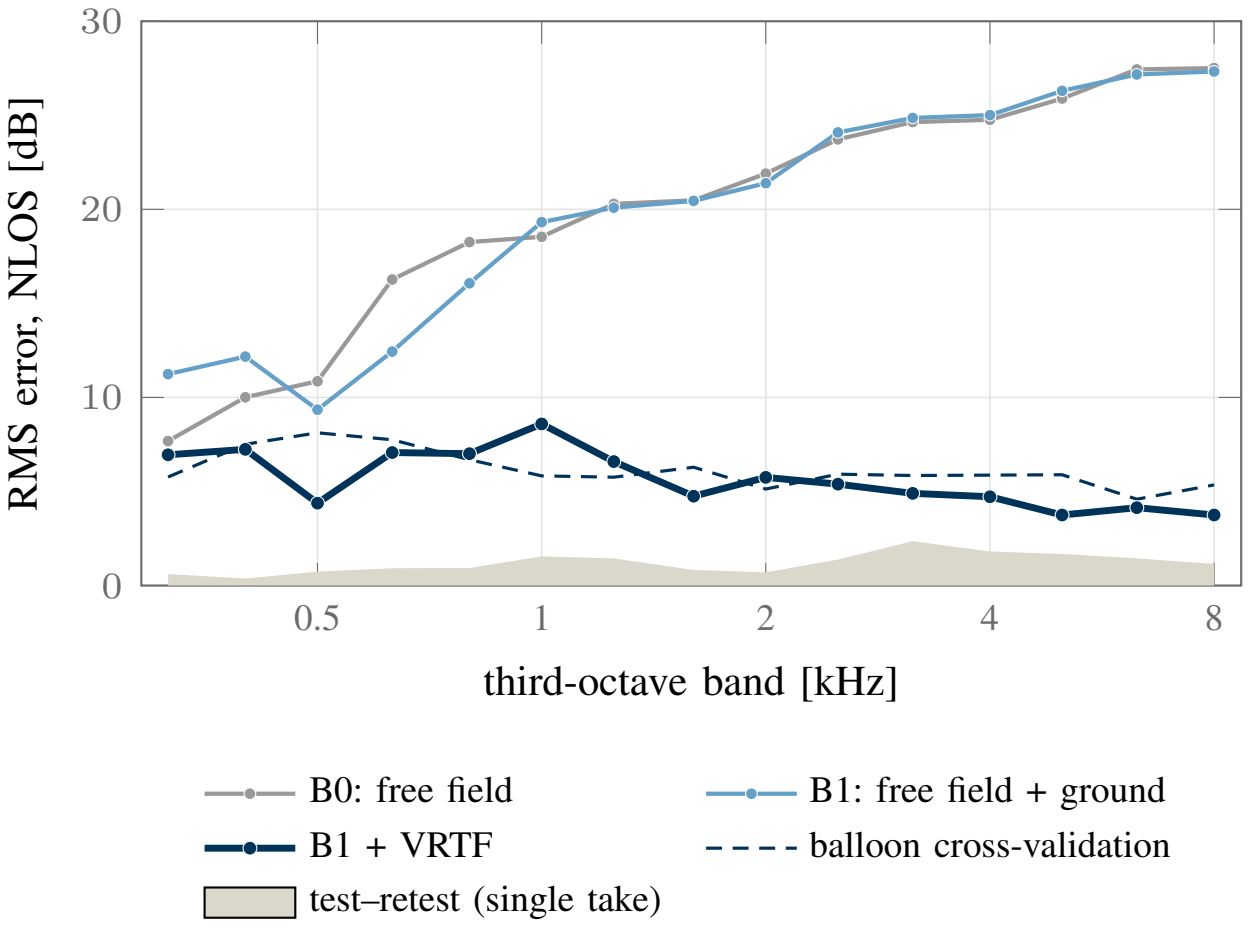

Fig.~\ref{fig:vrtf_lobes} shows the fitted model with the measured excess levels of all four corners.
In the unobstructed sector the excess level stays close to zero.
Once the body blocks the straight line, the level drops steeply beyond a corner azimuth of about $-50^\circ$, and on the opposite flank the shadow deepens with frequency, from \SI{-11}{\decibel} at \SI{0.5}{\kilo\hertz} to \SI{-20}{\decibel} at \SI{2}{\kilo\hertz} and \SI{-29}{\decibel} at \SI{8}{\kilo\hertz}.
At high frequencies each corner therefore hears mainly its own half of the surroundings.
This is exactly the directional information that a free-field receiver discards.

The measured points scatter around the model by several decibels.
Above \SI{1}{\kilo\hertz}, its cross-validated error of about \SI{5}{\decibel} is about \SI{2}{\decibel} lower than that of a nearest-neighbor interpolation of the atlas, and it rises to \SIrange{6}{8}{\decibel} at lower frequencies.
The anchored \acrshort{los} microphones put the noise floor of the estimator at about \SI{3}{\decibel} or less, so most of the remaining error is genuine scatter between bursts in the shadow.
The median residual per microphone stays within about \SI{1}{\decibel}, which justifies one model for all corners.
The outlier criterion removes 2 of the 80 bursts, and the speed of sound fitted with the microphone positions agrees with a nearby weather station within \SI{0.5}{\percent}.

The excess path in Fig.~\ref{fig:excess_path} vanishes in the unobstructed sector and grows along the opposite flank to about \SI{60}{\centi\meter} near the diagonally opposite corner.
The model captures this trend better than a nearest-neighbor interpolation, yet single events in the shadow scatter by about $\pm\SI{25}{\centi\meter}$.
The two microphones of a pair agree to a few centimeters, so this scatter is not channel noise.
Part of it is common to a burst, such as a position error, and near the shadow edge the ray test can label grazing paths as blocked.
In the deep shadow, several paths around either end of the vehicle, below it, and via the ground arrive within a few decibels of each other, and the \SI{-6}{\decibel} onset switches between them.
An energy centroid of the envelope in the \SIrange{1}{4}{\kilo\hertz} band would halve the scatter, but it depends on the source and shifts the loudspeaker data by about \SI{13}{\centi\meter} against the balloons.
The onset transfers without notable offset, so we keep it.

\subsection{Spot Check Against Baselines}
\label{sec:res_spot}
\begin{figure}[t]
    \centering
    \input{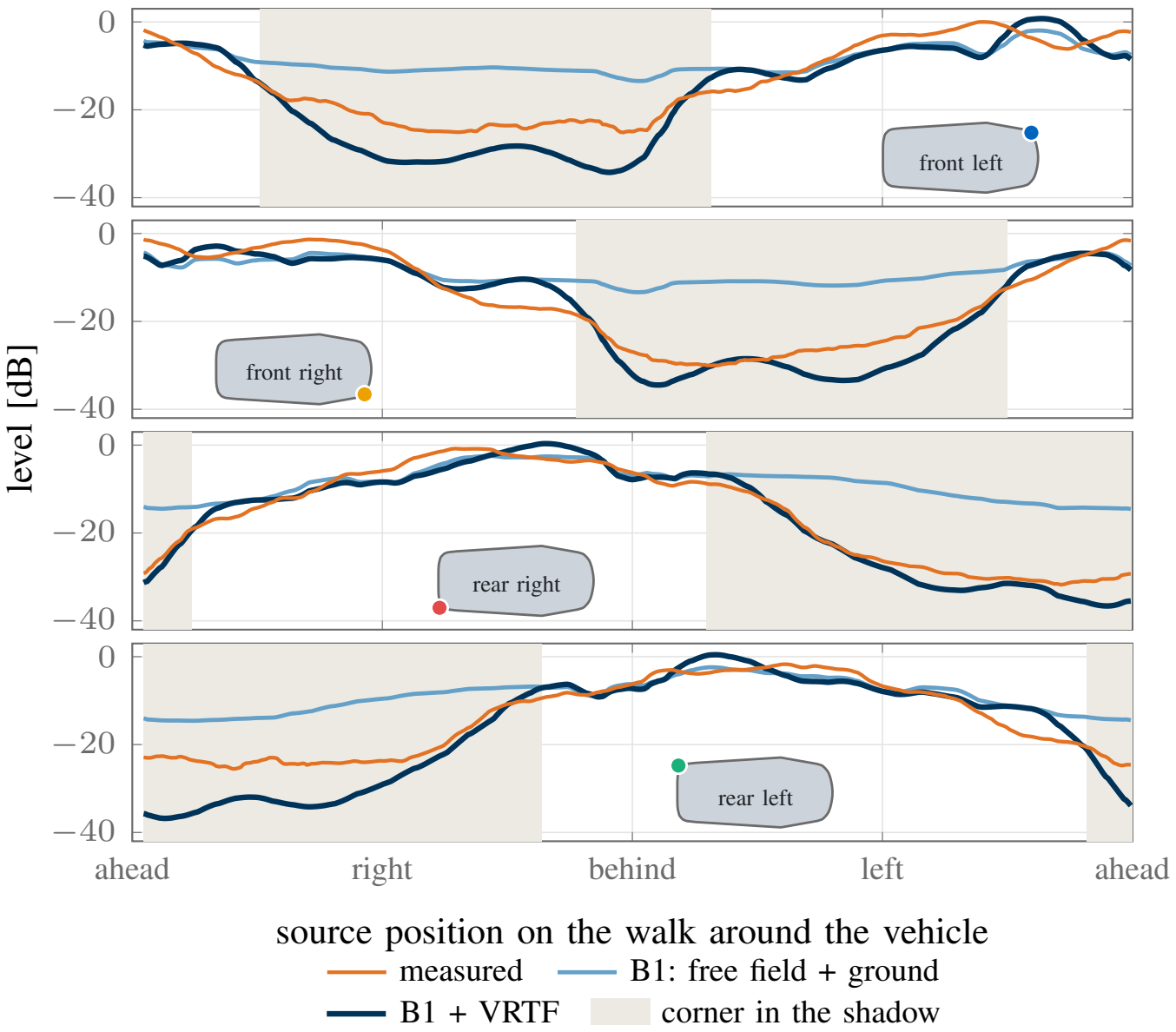}
    \caption{Walk around the parked vehicle at about \SI{2.5}{\meter} from the body. Siren level at each corner, averaged over one tone cycle and normalized to the loudest measured value.}
    \label{fig:ring_walk}
\end{figure}

Without the body, the error at the \acrshort{nlos} microphones (Fig.~\ref{fig:spot_error}) follows the depth of the shadow and reaches \SIrange{20}{27}{\decibel} above \SI{1}{\kilo\hertz}.
The ground model brings no improvement above \SI{1}{\kilo\hertz}, and at the lowest bands B1 is even worse than B0, since its interference pattern reacts strongly to small errors in the source and microphone heights.
With the \acrshort{vrtf}, the error drops to about \SI{5}{\decibel} above \SI{1}{\kilo\hertz} and to \SIrange{4}{9}{\decibel} below.
Except around \SI{1}{\kilo\hertz}, it matches the balloon cross-validation error, so the model carries over from bursts to a loudspeaker on another day without loss.
The test-retest error is far smaller, so the remaining error does not stem from the repeatability of the measurement.
The peak at \SI{1}{\kilo\hertz} stems from the two positions at \SI{8}{\meter}, where B1 predicts a deep first ground notch that the measurement does not show, and the anchor operator passes this mismatch on to all microphones of the position.

The errors of B1 + \acrshort{vrtf} carry a negative bias of a few decibels, so the measured shadow is somewhat deeper than predicted.
Part of it comes from the own-side sector without balloon levels.
There, the spot check finds the microphone next to the source about \SI{3}{\decibel} above the other \acrshort{los} microphones, a pressure increase at the flush-mounted capsule that the \SI{0}{\decibel} prior misses.
Raising the prior would remove about a quarter of the bias, but we keep the value that was fixed before the spot check so that the comparison stays independent.
The gain-free level differences between corners confirm the picture, as the \acrshort{vrtf} cuts their error to about a third.
For the excess path of the \acrshort{nlos} microphones, the \acrshort{rms} error falls from \SI{45}{\centi\meter} to \SI{25}{\centi\meter}, and its small mean offset shows that the delay convention of Sec.~\ref{sec:vrtf_sim} reproduces the measured onsets.

None of the uncertain inputs changes these results by much.
Varying the loudspeaker height, the temperature, the road model, the source positions, or the rear microphone height within their uncertainty alters the \acrshort{nlos} error of B1 + \acrshort{vrtf} by at most \SI{1}{\decibel}.

\subsection{Moving Source}
\label{sec:res_moving}
In Fig.~\ref{fig:ring_walk}, B1 changes only with the distance to the source, whereas the measured level drops by 10 to \SI{20}{\decibel} whenever a corner turns away from it.
The \acrshort{vrtf} reproduces these dips at every corner and lowers the \acrshort{rms} error over the shadowed observations from \SI{12.8}{\decibel} to \SI{6.1}{\decibel}.
While the right corners follow the model closely, the left corners stay up to \SI{10}{\decibel} above it when the source walks along the right flank.
They face a building about \SI{10}{\meter} to the left, whose reflections the short window of the estimator excludes but the continuous siren does not, which also explains the shallower shadow compared with the spot check.

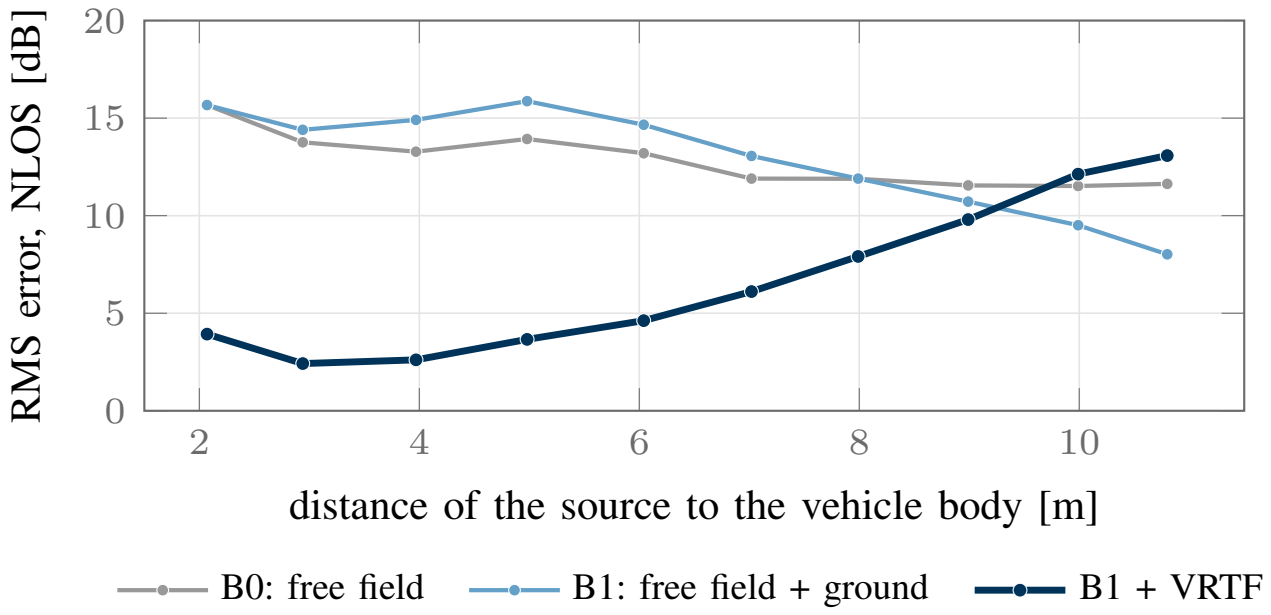
\begin{figure}[t]
    \centering
    \providecommand{\passbyerrordir}{figures/passby_error}%
\definecolor{cmuted}{HTML}{6B6B6B}\definecolor{cgrid}{HTML}{E4E4E4}\definecolor{cbzero}{HTML}{999999}%
\definecolor{cbone}{HTML}{64A0C8}\definecolor{cbtwo}{HTML}{003359}%
\begin{tikzpicture}
\begin{axis}[width=\columnwidth, height=0.47\columnwidth, xmin=1.5, xmax=11.5, ymin=0, ymax=20, xtick={2,4,6,8,10},
  ytick={0,5,10,15,20}, xlabel={distance of the source to the vehicle body [m]}, ylabel={\acrshort{rms} error, \acrshort{nlos} [dB]},
  label style={font=\footnotesize}, ticklabel style={font=\scriptsize, text=cmuted}, grid=major,
  grid style={cgrid, line width=0.3pt}, axis line style={cmuted}, tick style={cmuted},
  legend style={at={(0.5,-0.36)}, anchor=north, legend columns=3, draw=none, font=\scriptsize,
    /tikz/every even column/.append style={column sep=6pt}}, legend cell align=left]
  \addplot[cbzero, line width=0.8pt, mark=*, mark size=1.1pt, mark options={fill=cbzero, draw=white, line width=0.2pt}]
    table[col sep=comma, x=d, y=B0]{\passbyerrordir/passby_error.csv};
  \addlegendentry{B0: free field}
  \addplot[cbone, line width=0.8pt, mark=*, mark size=1.1pt, mark options={fill=cbone, draw=white, line width=0.2pt}]
    table[col sep=comma, x=d, y=B1]{\passbyerrordir/passby_error.csv};
  \addlegendentry{B1: free field + ground}
  \addplot[cbtwo, line width=1.3pt, mark=*, mark size=1.3pt, mark options={fill=cbtwo, draw=white, line width=0.2pt}]
    table[col sep=comma, x=d, y=B2]{\passbyerrordir/passby_error.csv};
  \addlegendentry{B1 + \acrshort{vrtf}}
\end{axis}
\end{tikzpicture}
    \caption{Pass-by along the left side of the vehicle at about \SI{2}{\meter} from the body. \acrshort{rms} error of the siren-band level at the \acrshort{nlos} microphones over the distance of the source to the body, pooled in distance ranges.}
    \label{fig:passby_error}
\end{figure}

For the pass-by (Fig.~\ref{fig:passby_error}), B1 + \acrshort{vrtf} stays between 2 and \SI{4}{\decibel} within about \SI{5}{\meter}, against 13 to \SI{16}{\decibel} for B0 and B1, in line with the spot check.
Beyond \SI{8}{\meter}, the measured shadow flattens to about \SI{9}{\decibel}, while the model still predicts almost \SI{20}{\decibel}, so its error exceeds that of the baselines beyond about \SI{9}{\meter}.
The static spot-check positions \SI{8}{\meter} ahead of and beside the vehicle show no such flattening.
The far pass-by positions, however, lie near the extension of the flank, where the azimuth seen from the array center describes the path around the body poorly.
Unlike the windowed spot check, the continuous siren also picks up the building reflections and the background noise.

\subsection{Implications and Limitations}
\label{sec:limits}
With the \acrshort{vrtf}, simulated body-mounted microphones come much closer to recorded ones where the difference is largest, in the vehicle's shadow at short range.
The improvement extends to the cues localization relies on.
The error of the level differences between microphones drops to about a third, and that of the arrival delay in the shadow from about \SI{1.3}{\milli\second} to \SI{0.7}{\milli\second}.
Several limitations bound this result.

The estimate is static and covers one vehicle on one asphalt, relative levels only, and \SIrange{315}{8000}{\hertz}, with a larger uncertainty below \SI{1}{\kilo\hertz}.
It assumes that the body shadows the ground-reflected path like the direct path (Sec.~\ref{sec:vrtf_def}), and it needs a vehicle hull to label the paths, which a \acrshort{lidar} scan can provide where no \acrshort{cad} model exists.

The model ignores distance and elevation, and the balloons burst about \SI{2}{\meter} from the hull.
The moving source confirms it up to about \SI{5}{\meter} but not beyond \SI{9}{\meter}.
Bursts at several distances and heights would allow a model covering both, and smaller or more distant balloons on the own side would avoid the clipping that leaves this sector to the prior.

The surroundings matter as much as the body.
Reflections from a building about \SI{10}{\meter} away raised the level in the shadow by up to \SI{10}{\decibel}.
The windowed estimate isolates the body, as a receiver response should.
An acoustic digital twin of real traffic scenes, however, also has to model the surroundings, for instance with image sources for nearby walls.
Measurements that estimate or validate the body response should therefore take place in an open area or window the impulse responses as our estimator does.

The loudspeaker directivity confounds the validation, which a calibrated omnidirectional source would remove.

\section{Conclusion}
\label{sec:conclusion}
We introduced the \acrshort{vrtf}, which describes how the vehicle body changes level and arrival time at the microphones mounted in it, and estimated it from balloon bursts without a calibrated source or reference microphone.
One model over the corner azimuth serves all microphones of the test vehicle and enters pyroadacoustics as a receiver response.
Against independent loudspeaker measurements, the simulated levels at shadowed microphones above \SI{1}{\kilo\hertz} deviate by about \SI{5}{\decibel} instead of \SIrange{20}{27}{\decibel}, and a moving source confirms this within about \SI{5}{\meter} of the body.
Since the same bursts calibrate the array geometry, one set of recordings ties the virtual microphones of an acoustic digital twin to the real ones in position and response.
Future work will extend the model to distance and elevation, apply it to further vehicles, and examine how far it narrows the sim-to-real gap of sound source localization.

\section*{Acknowledgment}
The authors used Claude (Anthropic) to assist with the analysis code, the code that renders the figures, and language editing in all sections. All ideas, methods, measurements, and conclusions are the authors’ own, and the authors take full responsibility for the content of this paper.

\bibliographystyle{IEEEtran}
\bibliography{literature}
\end{document}